\documentclass[conference]{IEEEtran}
\IEEEoverridecommandlockouts
\usepackage[T1]{fontenc}
\usepackage{cite}
\usepackage{amsmath,amssymb,amsfonts}
\usepackage{graphicx}
\usepackage{textcomp}
\usepackage{booktabs}
\usepackage{xcolor}
\newcommand{\Ron}{R_{\mathrm{on}}}
\newcommand{\Tj}{T_{\mathrm{j}}}
\newcommand{\Nninety}{N_{90}}
\newcommand{\MDD}{\mathrm{MDD}_{90}}
\begin{document}

\title{Detectability Limits of SiC MOSFET Wear-Out Monitoring Under Junction-Temperature Uncertainty
\thanks{This work was supported by the HiPower~5.0 project. The HiPower~5.0 project (Grant Agreement No.~101194250) is supported by the Chips Joint Undertaking and its members. Co-funded by the European Union.}}

\makeatletter
\newcommand{\linebreakand}{\end{@IEEEauthorhalign}\hfill\mbox{}\par\vspace{4pt}\mbox{}\hfill\begin{@IEEEauthorhalign}}
\makeatother
\author{\IEEEauthorblockN{\makebox[0.4\textwidth]{Eymen Ipek}}
\IEEEauthorblockA{\textit{Graz University of Technology} and\\
\textit{Virtual Vehicle Research GmbH}, Graz, Austria\\
eymen.ipek@student.tugraz.at}
\and
\IEEEauthorblockN{\makebox[0.4\textwidth]{Puneet Sharma}}
\IEEEauthorblockA{\textit{Fraunhofer Institute for Electronic}\\
\textit{Nano Systems ENAS}\\
Chemnitz, Germany\\
puneet.sharma@enas.fraunhofer.de}
\linebreakand
\IEEEauthorblockN{\makebox[0.4\textwidth]{Tobias Horn}}
\IEEEauthorblockA{\textit{Center for Micro and Nano Technologies (ZfM)}\\
\textit{Chemnitz University of Technology}\\
Chemnitz, Germany\\
tobias.horn@etit.tu-chemnitz.de}
\and
\IEEEauthorblockN{\makebox[0.4\textwidth]{Mario Hirz}}
\IEEEauthorblockA{\textit{Graz University of Technology}\\
Graz, Austria\\
mario.hirz@tugraz.at}}

\maketitle

\begin{abstract}
As a SiC MOSFET ages, its on-state resistance increases, so this resistance can be used to monitor wear-out. However, the resistance also changes strongly with the junction temperature. In an inverter, this temperature cannot be measured directly and must be estimated. Errors in the estimate can therefore hide real aging or cause false alarms. This paper asks how small a resistance increase can still be detected reliably, and how accurate the temperature estimate must be. We define the minimum detectable degradation $\MDD$ as the smallest resistance increase that is detected with 90\% probability while a healthy device causes a false alarm in only 1\% of the decisions. This metric does not depend on an assumed aging law. A framework based on Neyman-Pearson detection theory describes how temperature uncertainty, correlated errors, averaging and drift affect $\MDD$. Electro-thermal simulations show that a session-to-session temperature uncertainty of 1~K increases the single-session detection limit from 0.05\% to 1.7\%. Averaging over several sessions reduces random errors, but it makes the decision more sensitive to a slow drift of the temperature estimate. If a fixed thermal model is used, aging of the thermal path appears as an increase of the electrical resistance. The framework is evaluated by injecting synthetic and empirical temperature errors into the measured aging trajectories of six power-cycled SiC MOSFETs. When the measured drift is included, the analytical predictions agree with the empirical detection limits within 0.14 percentage points. The results give quantitative requirements for reliable condition monitoring of SiC-based power converters.
\end{abstract}

\begin{IEEEkeywords}
Condition monitoring, detection theory, junction temperature, on-state resistance, silicon carbide MOSFET
\end{IEEEkeywords}

%======================================================================
\section{Introduction}
%======================================================================
\bstctlcite{BSTcontrol}
Silicon carbide (SiC) MOSFETs are used in traction inverters because they switch fast and have low losses. During operation, every acceleration and braking heats and cools the device. The different materials of the package expand by different amounts, and after many such thermal cycles the package wears out. Typical wear-out mechanisms are bond-wire lift-off and die-attach (solder) fatigue; they are a dominant end-of-life mechanism of SiC power modules. The automotive qualification guideline AQG~324 therefore defines the end of life as a 5\% increase of the forward voltage or a 20\% increase of the thermal resistance \cite{aqg324,zhang2026pct,pu2022}.

If the wear-out can be detected during operation, the converter can be repaired before it fails. This is called \emph{condition monitoring}. The on-state resistance $\Ron$ is the most accessible aging indicator, because a gate driver can sample the on-state voltage and the current \cite{ghimire2014,degrenne2019}. The difficulty is that $\Ron$ also depends on the junction temperature $\Tj$, i.e., the temperature of the semiconductor chip, and this dependence is much stronger than the effect of package aging. In an inverter, $\Tj$ cannot be measured with a sensor on the chip. It is only \emph{estimated}, either from a thermal model or from a temperature-sensitive electrical parameter (TSEP), and both estimates can themselves drift as the device ages \cite{avenas2012,eleffendi2016,wang2021thermal,luo2020vth}. Fig.~\ref{fig:chain} shows the resulting monitoring chain and where the errors enter.

\begin{figure}[t]
\centering
\includegraphics[width=\columnwidth]{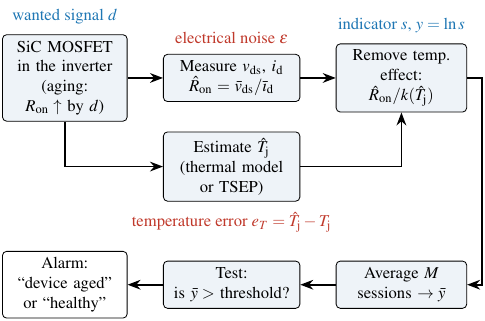}
\caption{Monitoring chain considered in this paper. The measured on-state resistance is corrected for the estimated junction temperature, averaged and compared with a threshold. The wanted signal is the aging $d$ (blue); the temperature error $e_T$ and the electrical noise $\varepsilon$ (red) disturb the decision.}
\label{fig:chain}
\end{figure}

Several detectors have been demonstrated on a few power-cycled devices. Examples are detectors based on principal component analysis (PCA) residuals \cite{anderson2011pca,oconnor2014pca,chen2020pca,mcmenemy2019pca}, the Mahalanobis distance \cite{patil2015}, model residuals \cite{yang2022} and temperature-compensated $\Ron$ \cite{singh2026tpel}. In these studies, $\Tj$ was often controlled by the tester. In addition, the probability of detecting aging at a fixed false-alarm rate was not related to the error of the temperature estimate. It is therefore still open how well such detectors work in the field, where the temperature is uncertain.

This paper answers two questions: How large must a degradation be before it can be detected reliably? And how accurate must the temperature estimate be? We do not develop a new detection theory. Instead, we apply standard Neyman-Pearson detection theory and combine it with the physics of SiC devices. The contributions are:
\begin{enumerate}
\item a detectability framework with the metric $\MDD$, which is independent of the aging law, and a bound for averaged decisions with correlated errors and drift; the bound is checked against label-free and sequential detectors;
\item an analysis of the electro-thermal cross-sensitivity, i.e., how aging of the thermal path appears in the compensated resistance;
\item an evaluation on the measured aging trajectories of six SiC MOSFETs, using their measured temperature sensitivities and an empirical temperature error.
\end{enumerate}
Section~\ref{sec:background} explains the physical and statistical basics. Section~\ref{sec:theory} derives the detection limit. Sections~\ref{sec:sim} and~\ref{sec:results} describe the simulation and its results, and Section~\ref{sec:exp} evaluates the framework with measured data. Sections~\ref{sec:disc} and~\ref{sec:concl} discuss the limitations and conclude.

%======================================================================
\section{Background}
\label{sec:background}
%======================================================================
\subsection{Why Temperature Matters}
The on-state resistance of a SiC MOSFET rises with temperature. We describe this with the normalized temperature dependence
\begin{equation}
k(\Tj)=\frac{\Ron(\Tj)}{R_{\mathrm{on},25}}=1+c_1\Delta T+c_2\Delta T^2,\quad \Delta T=\Tj-25~^\circ\mathrm{C}.
\label{eq:k}
\end{equation}
The relative temperature coefficient
\begin{equation}
S_T=\frac{1}{k}\,\frac{\partial k}{\partial \Tj}
\label{eq:st}
\end{equation}
says by how many percent $\Ron$ changes per kelvin. For the device simulated here, $S_T=0.47\%$/K. Fig.~\ref{fig:ktemp} shows why this is a problem. A device that has aged by 5\% and operates at 75~$^\circ$C has the same resistance as a healthy device at about 85~$^\circ$C. A 5\% aging signal therefore corresponds to a temperature change of only about 10-11~K. Conversely, an error of only 1~K in the temperature estimate looks like an aging of about 0.47\%.

\begin{figure}[t]
\centering
\includegraphics[width=\columnwidth]{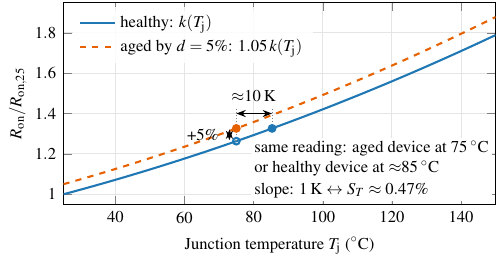}
\caption{Normalized on-state resistance versus junction temperature for the simulated device (datasheet fit \eqref{eq:k}). A 5\% aging (dashed) shifts the curve by the same amount as a temperature rise of about 10~K. Hence, small temperature errors can hide or mimic aging.}
\label{fig:ktemp}
\end{figure}

The usual remedy is to \emph{compensate} the measurement: the measured resistance is divided by $k(\hat T_\mathrm{j})$, where $\hat T_\mathrm{j}$ is the estimated temperature. If the estimate is perfect, the result no longer depends on temperature. If the estimate has an error, part of the temperature effect remains in the result.

\subsection{Basic Terms of Detection}
A monitor must decide between two cases: the device is healthy (hypothesis $H_0$) or its resistance has increased (hypothesis $H_1$). Because the measurement is noisy, two kinds of mistakes are possible. A \emph{false alarm} means that a healthy device is declared aged; its probability per decision is $\alpha$. A \emph{missed detection} means that an aged device is declared healthy. The \emph{detection probability} $P_\mathrm{d}$ is the probability that an aged device is correctly declared aged. In this paper, we always fix $\alpha=1\%$ and ask which degradation reaches $P_\mathrm{d}=90\%$. This degradation is the minimum detectable degradation $\MDD$. A small $\MDD$ means that aging is detected early.

We use the standard normal (Gaussian) distribution with cumulative distribution function $\Phi$. Its quantile $z_p$ is the value below which a fraction $p$ of the distribution lies, e.g., $z_{0.99}=2.33$ and $z_{0.9}=1.28$.

%======================================================================
\section{Detectability Framework}
\label{sec:theory}
%======================================================================
Table~\ref{tab:sym} summarizes the most important symbols of this section.

\begin{table}[t]
\centering
\caption{Main symbols and terms}
\label{tab:sym}
\setlength{\tabcolsep}{3pt}
\begin{tabular}{@{}ll@{}}
\toprule
Symbol & Meaning \\
\midrule
window & 50~ms interval in which $v_\mathrm{ds}$ and $i_\mathrm{d}$ are averaged \\
session & one operating period, e.g., one drive ($W$ windows) \\
decision & one alarm/no-alarm test based on $M$ sessions \\
cycle & one heating-cooling cycle; lifetime $N_\mathrm{EOL}$ cycles \\
$d$ & relative increase of $\Ron$ (the aging signal) \\
$d_\mathrm{th}$ & relative increase of the thermal resistance $R_\mathrm{th,jc}$ \\
$e_T$ & temperature estimation error $\hat T_\mathrm{j}-\Tj$ \\
$S_T$ & relative temperature coefficient of $\Ron$ (\%/K) \\
$\sigma_T$ & standard deviation of the session temperature error \\
$\rho$ & correlation of the errors of consecutive sessions \\
$\delta$ & slow drift of $\hat T_\mathrm{j}$ over the lifetime \\
$\alpha$, $P_\mathrm{FA}$ & false-alarm probability per decision \\
$P_\mathrm{d}$ & detection probability \\
$\MDD$ & smallest $d$ detected with $P_\mathrm{d}=90\%$ at $\alpha=1\%$ \\
$\Nninety$ & cycle count at which $P_\mathrm{d}=90\%$ (depends on aging law) \\
\bottomrule
\end{tabular}
\end{table}

\subsection{Three Time Scales}
The monitor works on three time scales, as illustrated in Fig.~\ref{fig:timescale}. Within a \emph{window} of 50~ms, the on-state voltage and current are averaged. This gives a resistance estimate $\hat R_{\mathrm{on},w}=\bar v_{\mathrm{ds}}/\bar\imath_\mathrm{d}$ and an estimated temperature $\hat T_{\mathrm{j},w}$. A \emph{session} is one operating period with roughly constant cooling, for example one drive. It contains $W$ windows in which the current is above 10~A. A \emph{decision} combines $M$ consecutive sessions. Over its lifetime, the monitor makes many decisions.

\begin{figure}[t]
\centering
\includegraphics[width=\columnwidth]{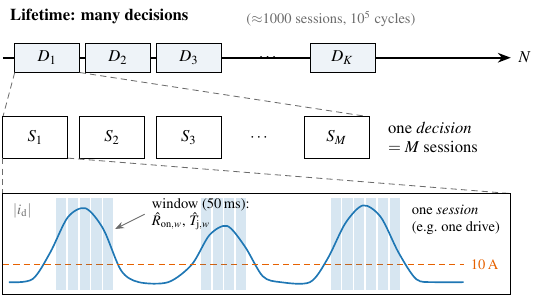}
\caption{Time scales of the monitor. Each window above 10~A gives one resistance and temperature estimate; the windows of one operating period form a session; $M$ sessions form one decision; a lifetime contains many decisions.}
\label{fig:timescale}
\end{figure}

\subsection{Measurement Model}
For each session, the compensated indicator is the mean of the temperature-compensated window resistances, normalized to its healthy mean $\bar r_0$ \cite{singh2026tpel}:
\begin{equation}
s=\frac{1}{W}\sum_{w}\frac{\hat R_{\mathrm{on},w}}{k(\hat T_{\mathrm{j},w})}\Big/\bar r_{0}.
\label{eq:scomp}
\end{equation}
A healthy device with a perfect temperature estimate gives $s\approx1$. In general, $s$ combines three effects: the actual degradation, the temperature error and the electrical noise. Let $\Ron$ have increased by the relative amount $d$, and let the temperature estimate have the error $e_T=\hat T_\mathrm{j}-T_\mathrm{j}$. Then, to first order,
\begin{equation}
y=\ln s\approx d-S_T\,e_T+\varepsilon,
\label{eq:meas}
\end{equation}
where $\varepsilon$ collects the electrical measurement errors. The sign is important. If the temperature is overestimated ($e_T>0$), the compensation removes too much, and degradation is hidden. If the temperature is underestimated ($e_T<0$), the compensation removes too little, and a healthy device can look aged.

Equation \eqref{eq:meas} also shows a fundamental limit. The degradation $d$ and the temperature error $e_T$ appear only in the combination $d-S_Te_T$. Therefore, no detector that observes only this single indicator can separate them in one observation, whether it is physics-based or learned from data. Detection is only possible because the two quantities behave differently over time: random session-to-session errors average out, while the degradation $d$ persists. Constant errors are also harmless, because they are absorbed in the healthy mean $\bar r_0$. Errors that change as slowly as the aging, such as a drift of $\hat T_\mathrm{j}$, are not absorbed.

\subsection{Neyman-Pearson Bound}
A decision tests $H_0$ (healthy, $d=0$) against $H_1$ ($\Ron$ increased by $d>0$). The test statistic is the block mean $\bar y$ of the $M$ session values $y$. We make the following assumptions: $\bar y$ is Gaussian with known variance $\sigma_y^2$; $d$ is constant within a decision; and $S_Te_T\ll1$. Then $\bar y\sim\mathcal N(0,\sigma_y^2)$ under $H_0$ and $\bar y\sim\mathcal N(d,\sigma_y^2)$ under $H_1$. Fig.~\ref{fig:np}(a) shows these two distributions.

The Neyman-Pearson lemma states which test detects best for a given false-alarm probability. Here, the likelihood ratio grows monotonically with $\bar y$, so the best test is simply a threshold on $\bar y$: the monitor raises an alarm if $\bar y>z_{1-\alpha}\sigma_y$. The threshold is chosen such that a healthy device exceeds it with probability $\alpha$ (red area in Fig.~\ref{fig:np}(a)). The detection probability is the blue area,
$P_\mathrm{d}=\Phi(d/\sigma_y-z_{1-\alpha})$. It reaches 0.9 when the aged distribution lies $z_{0.9}\sigma_y$ to the right of the threshold, i.e., at
\begin{equation}
\MDD=\big(z_{1-\alpha}+z_{0.9}\big)\,\sigma_y,
\label{eq:rule}
\end{equation}
with $z_{0.99}+z_{0.9}=3.61$. In words: \emph{a degradation is detected reliably if it is about 3.6 times larger than the standard deviation of the decision statistic.} This optimality holds for tests based on the scalar block mean; tests that weight sessions according to their covariance may detect better when the errors are correlated.

\begin{figure}[t]
\centering
\includegraphics[width=\columnwidth]{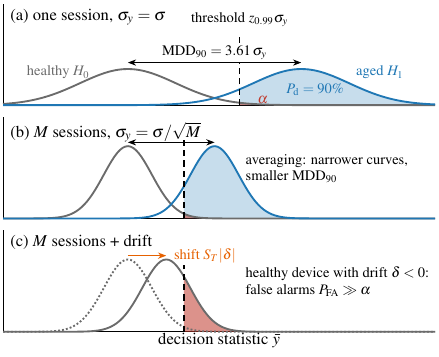}
\caption{Illustration of the detection limit (schematic). (a) Distributions of the decision statistic for a healthy and an aged device; the threshold fixes the false-alarm probability $\alpha=1\%$ (red), and $\MDD$ is the shift at which $P_\mathrm{d}=90\%$ (blue). (b) Averaging $M$ independent sessions narrows both distributions and reduces $\MDD$. (c) A drift of the temperature estimate shifts the healthy distribution and increases the false-alarm probability.}
\label{fig:np}
\end{figure}

\subsection{Effect of Averaging and Correlation}
The bound \eqref{eq:rule} needs $\sigma_y$. Three random error sources contribute: a session temperature error with standard deviation $\sigma_T$, a window temperature noise $\sigma_\mathrm{w}$, and an electrical noise $\sigma_\varepsilon$ per session. The session errors may be correlated, with autocorrelation $\rho_k$ between sessions that are $k$ sessions apart. Then
\begin{equation}
\sigma_y^2=\frac{S_T^2\sigma_T^2}{M_\mathrm{eff}}+\frac{S_T^2\sigma_\mathrm{w}^2/W+\sigma_\varepsilon^2}{M},
\label{eq:sigy}
\end{equation}
\begin{equation}
M_\mathrm{eff}=M\Big/\Big[1+2\textstyle\sum_{k=1}^{M-1}\big(1-\frac{k}{M}\big)\rho_k\Big].
\label{eq:meff}
\end{equation}
The first term of \eqref{eq:sigy} is the temperature error multiplied by the sensitivity $S_T$, as in \eqref{eq:meas}. Averaging reduces it, but only by the \emph{effective} number of sessions $M_\mathrm{eff}$. For independent sessions, $\rho_k=0$, $M_\mathrm{eff}=M$, and $\MDD$ decreases with $1/\sqrt M$ (Fig.~\ref{fig:np}(b)). If the errors of consecutive sessions are correlated, a new session repeats part of the previous error and carries less new information, so $M_\mathrm{eff}<M$. We model this with a first-order autoregressive (AR(1)) error, in which each session error keeps a fraction $\rho$ of the previous one. Then $\rho_k=\rho^k$, and $M_\mathrm{eff}\to M(1-\rho)/(1+\rho)$ for $M\gg(1+\rho)/(1-\rho)$. For example, with $\rho=0.6$, \eqref{eq:meff} shows that 20 sessions are worth only about 5.5 independent sessions.

\subsection{Effect of Drift}
A drift $\delta$ of $\hat T_\mathrm{j}$ relative to the time when the baseline was learned behaves differently from random errors. It shifts every session by $-S_T\delta$, so it does not average out (Fig.~\ref{fig:np}(c)). Its direction matters. An overestimating drift ($\delta>0$) hides degradation and raises $\MDD$ by $S_T\delta$. An underestimating drift ($\delta<0$) mimics degradation and raises the false-alarm probability of a healthy device to
\begin{equation}
P_\mathrm{FA}=\Phi\big(S_T|\delta|/\sigma_y-z_{1-\alpha}\big).
\label{eq:drift}
\end{equation}
Averaging makes $\sigma_y$ smaller, so the same drift becomes \emph{more} visible relative to the noise. Averaging therefore makes drift more harmful. If we require $P_\mathrm{FA}\le P_\mathrm{FA}^\ast$ at the end of life, the allowable drift is
\begin{equation}
|\delta|\le\frac{\sigma_y}{S_T}\big(z_{1-\alpha}-z_{1-P_\mathrm{FA}^\ast}\big)\approx\frac{\sigma_T}{\sqrt{M_\mathrm{eff}}}\big(z_{1-\alpha}-z_{1-P_\mathrm{FA}^\ast}\big),
\label{eq:driftlim}
\end{equation}
where the approximation holds when the temperature error dominates $\sigma_y$.

Equations \eqref{eq:rule}-\eqref{eq:driftlim} give the best performance that is achievable under the stated assumptions. A real detector estimates its baseline and threshold from finite data and may perform worse. Moreover, $\alpha$ is a probability \emph{per decision}. With $K$ independent decisions over the lifetime, the probability of at least one false alarm is $1-(1-\alpha)^K$, which approaches 100\% for large $K$.

\subsection{Detectors, Data Sets and Metrics}
We compare the compensated indicator $s$ and the raw session mean of $\hat R_\mathrm{on}$ with three \emph{label-free} detectors. These detectors do not use the datasheet function $k$; instead, they learn the temperature dependence from healthy data:
\begin{itemize}
\item PCA on $[\hat R_\mathrm{on},\hat T_\mathrm{j},\hat I]$ (two components) \cite{jackson1979,macgregor1995}. PCA finds the main directions in which healthy data vary; the squared prediction error (SPE) measures how far a new point lies from this healthy pattern.
\item The same PCA on the linearized features $[\ln\hat R_\mathrm{on},\hat T_\mathrm{j},\hat T_\mathrm{j}^2,\hat I]$ (three components).
\item The \emph{polynomial residual}: the mean residual of a least-squares fit $\ln\hat R_\mathrm{on}\approx b_0+b_1\hat T_\mathrm{j}+b_2\hat T_\mathrm{j}^2+b_3\hat I$ learned on healthy data.
\end{itemize}
For each simulated device (one \emph{realization}), three independent data sets are drawn. First, 60 healthy sessions are used to learn $\bar r_0$, the PCA and the regression. Second, 1000 healthy decisions set the threshold as their 99th percentile, so that $\alpha=1\%$. Third, 300 test decisions per degradation level give $P_\mathrm{d}$. $\MDD$ is the interpolated $d$ at which $P_\mathrm{d}$ first reaches 0.9.

As a secondary, more intuitive metric, $\Nninety$ is the cycle count at which $P_\mathrm{d}=0.9$ is reached under an assumed aging law. Unlike $\MDD$, it depends on how fast the device ages. All results are medians of 30 realizations with 95\% bootstrap confidence intervals (CIs). These CIs express only the Monte Carlo uncertainty of the simulation; the variability between real devices is assessed in Section~\ref{sec:exp}. If a degradation is not detected before the end of life, the result is \emph{right-censored}; a median is reported as censored if fewer than half of the realizations are detected.

%======================================================================
\section{Simulation Model}
\label{sec:sim}
%======================================================================
The simulation reproduces the monitoring chain of Fig.~\ref{fig:chain} for one SiC MOSFET in a traction inverter. It consists of four parts: the current profile, the electro-thermal device model, the aging model and the measurement errors.

\emph{Current profile:} A 5~s current segment was derived from the WLTP drive cycle with a PLECS model of a three-level T-type traction inverter. It is not a complete drive cycle. For the monitored 1200~V SiC MOSFET, it contains three conduction pulses of up to about 40~A. Its 48 windows above 10~A form one session.

\emph{Device and thermal model:} The junction temperature follows the quasi-static model $T_\mathrm{j}=T_\mathrm{c}+R_{\mathrm{th,tot}}I^2\Ron(T_\mathrm{j})$, i.e., the chip is warmer than the coolant by the loss times the thermal resistance. Here, $\Ron=R_{\mathrm{on},25}(1+d)k(T_\mathrm{j})$ and $R_{\mathrm{th,tot}}=R_{\mathrm{th,jc}}(1+d_\mathrm{th})+R_{\mathrm{th,cs}}$. The model is solved per window and includes conduction losses only. The function $k$ is fitted to the datasheet of a 1200~V automotive SiC MOSFET \cite{aimcq120r020m1t} ($c_1=4.56\times10^{-3}$/K, $c_2=1.40\times10^{-5}$/K$^2$). Its local sensitivity is $S_T=0.47\%$/K between 50 and 100~$^\circ$C. The thermal resistances are $R_{\mathrm{th,jc}}=0.40$~K/W (including the thermal interface material, TIM) and $R_{\mathrm{th,cs}}=0.20$~K/W. The value $R_{\mathrm{on},25}=39.6$~m$\Omega$ is taken from the PLECS model, not from the datasheet (19~m$\Omega$). It sets the loss, whereas $S_T$ depends only on $k$. The coolant temperature is drawn for each session from 40-90~$^\circ$C. Therefore, $\Tj$ varies by about 50~K between sessions, whereas a 5\% resistance increase corresponds to only about 11~K.

\emph{Aging model:} Aging follows the illustrative cubic laws $d=0.005x+0.010x^2+0.035x^3$ and $d_\mathrm{th}=0.02x+0.04x^2+0.14x^3$ with $x=N/N_\mathrm{EOL}$. They reach the AQG~324 criteria (+5\% and +20\%) at $N_\mathrm{EOL}=10^5$ cycles. These laws are not fitted to failure data. They affect $\Nninety$, but not $\MDD$.

\emph{Measurement errors:} The monitor observes $\hat v=v+\delta_v+n_v$, $\hat\imath=(1+\epsilon_i)i+n_i$ and $\hat T_\mathrm{j}=T_\mathrm{j}+b_\mathrm{dev}+b_\mathrm{ses}+n_\mathrm{win}+\delta$. The electrical errors are a per-device voltage offset and current gain error (standard deviations 2~mV and 0.5\%) and sample noise (3~mV and 0.2~A, 100 samples per window). The temperature error has four parts: a constant device bias $b_\mathrm{dev}$, an AR(1) session error $b_\mathrm{ses}$, window noise $n_\mathrm{win}$ and an optional linear drift $\delta=\delta_\mathrm{EOL}N/N_\mathrm{EOL}$. The three random temperature components have standard deviations $\sigma_T$, $\sigma_T$ and $0.25\sigma_T$, with $\sigma_T=0$-5~K. Unless stated otherwise, $\rho=0$, $\delta=0$, and only $\Ron$ ages.

%======================================================================
\section{Simulation Results}
\label{sec:results}
%======================================================================
\subsection{Temperature Error Sets the Detection Limit}
The first question is which error source limits detection. The answer is the session-to-session temperature error. With an ideal temperature estimate, the compensated indicator detects a resistance increase of only 0.047\% (Fig.~\ref{fig:mdd}(a)). Electrical measurement noise is therefore not the limiting factor. With a temperature error, $\MDD$ grows with $\sigma_T$. At $\sigma_T=1$~K, it is 1.70\% for single sessions and 0.38\% when $M=20$ sessions are averaged.

The simple bound \eqref{eq:rule}-\eqref{eq:meff} with $S_T=0.47\%$/K predicts these results well. For the compensated indicator and the polynomial residual up to 3~K, it agrees with all configurations of Figs.~\ref{fig:mdd}(a) and \ref{fig:corr}(a) within 0.07 percentage points (pp), or 3\%. The bound can also be used in reverse, to find the required estimation accuracy. For example, $3.61\times0.47\%/\mathrm{K}\times1~\mathrm{K}\approx1.70\%$; to detect a 1\% increase in one session, the temperature error must therefore satisfy $\sigma_T<0.59$~K.

The polynomial residual learns the same smooth temperature dependence from data. Consequently, it matches the compensated indicator within the CIs. The linearized PCA residual performs worse: it needs an 8\% higher degradation for single sessions and 60\% more at $M=20$. There are two reasons. Its squared statistic is two-sided, i.e., it also reacts to decreases, and the retained PCA subspace absorbs part of the shift. Fig.~\ref{fig:mdd}(b) shows the secondary metric $\Nninety$. Unlike $\MDD$, it depends on the aging law. At 1~K, 90\% detection is reached after 65.1k cycles for single sessions and after 31.9k cycles for $M=20$.

\begin{figure}[t]
\centering
\includegraphics[width=\columnwidth]{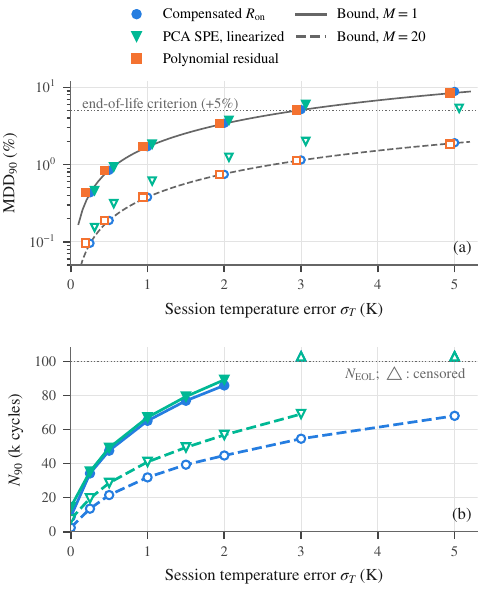}
\caption{(a) Minimum detectable degradation $\MDD$ versus session temperature error, for single sessions (filled markers) and for decisions averaging $M=20$ sessions (open markers); median and 95\% CI of 30 realizations. Lines: bound \eqref{eq:rule}-\eqref{eq:meff}. (b) Secondary metric $\Nninety$ (cycle count at 90\% detection) under the assumed cubic aging law; $\triangle$: median censored at the end of life $N_\mathrm{EOL}$.}
\label{fig:mdd}
\end{figure}

\subsection{Error Components, Coefficient Error and Baseline}
Next, we ask which part of the temperature error matters. To isolate their effects, the error components are evaluated one at a time, each with a standard deviation of 1~K.
\begin{itemize}
\item A \emph{constant device bias} hardly delays detection ($\Nninety=9.4$k cycles; ideal: 8.8k), because the per-device baseline $\bar r_0$ absorbs it.
\item \emph{Window noise} largely averages out within a session (25.6k cycles).
\item The \emph{session error} alone gives 64.4k cycles, as much as all components together. It is the dominant component.
\end{itemize}
The compensation function $k$ may also be inaccurate. An error of $\pm10\%$ ($\pm20\%$) in the coefficient $c_1$ raises $\MDD$ of the compensated indicator at 1~K from 1.70\% to 2.05-2.21\% (2.91-3.15\%). The polynomial residual is unaffected, because it learns the temperature dependence of each device itself. Finally, the baseline should be learned per device. A fleet baseline, fitted on 20 other devices, raises $\Nninety$ at $M=20$ from 32.0k to 75.6k cycles, because each device has its own offsets and bias.

\subsection{Correlated Session Errors and Drift}
The bound predicts that averaging helps less when the errors are correlated, and that averaging makes drift more harmful. Both effects are confirmed in Fig.~\ref{fig:corr}.

Averaging becomes less effective when the temperature errors of consecutive sessions are correlated (Fig.~\ref{fig:corr}(a)). If the correlation coefficient rises from 0 to 0.6, $\MDD$ for 20 sessions rises from 0.38\% to 0.72\%. At $\rho=0.9$, it is 1.27\%, only 25\% below a single session. Strongly correlated errors should therefore be modeled rather than simply averaged.

Drift interacts with averaging in the opposite way. Consider an underestimating drift that reaches $-0.5$~K at the end of life. For a healthy device, it raises the false-alarm probability per decision at the end of life to 3.4\% for single sessions, but to 47\% for $M=20$. For $-1$~K, the values are 10\% and 98\% (Fig.~\ref{fig:corr}(b)), as predicted by \eqref{eq:drift}. Equation \eqref{eq:driftlim} turns this into a requirement. With a 1~K session error, independent sessions and an accepted $P_\mathrm{FA}^\ast=5\%$, the allowable underestimating drift is 0.15~K for $M=20$ and 0.68~K for single sessions. This limit is independent of $S_T$.

\begin{figure}[t]
\centering
\includegraphics[width=\columnwidth]{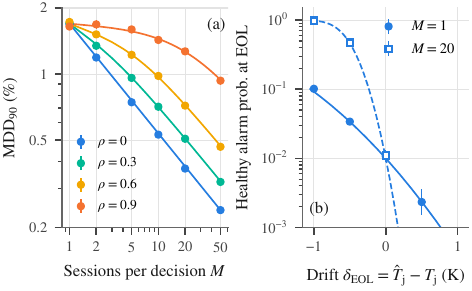}
\caption{Compensated indicator, $\sigma_T=1$~K. (a) $\MDD$ versus the number of sessions per decision for AR(1) session errors with correlation $\rho$; markers: simulation (median, 95\% CI); lines: \eqref{eq:rule} with the exact $M_\mathrm{eff}$ \eqref{eq:meff}. (b) False-alarm probability per decision of a healthy device at the end of life under a linear drift of $\hat T_\mathrm{j}$; markers: simulation (95\% Wilson interval); lines: \eqref{eq:drift}.}
\label{fig:corr}
\end{figure}

\subsection{Sequential Monitoring}
\label{sec:seq}
So far, each decision was evaluated on its own. A real monitoring system makes decisions repeatedly and raises an alarm the first time the statistic exceeds its threshold. Over many decisions, a threshold set for 1\% false alarms per decision almost certainly causes a false alarm at some point (Table~\ref{tab:seq}, first row). Thresholds must therefore be calibrated for the whole lifetime.

We simulate 1000 sessions per life ($\sigma_T=1$~K, cubic aging law) and compare three common control charts \cite{montgomery2013}:
\begin{itemize}
\item a \emph{Shewhart chart}, which tests every single session;
\item a \emph{block mean} of 20 sessions;
\item an \emph{exponentially weighted moving average} (EWMA, $\lambda=0.05$), which averages all past sessions with weights that decrease for older sessions.
\end{itemize}
The thresholds are the 99th percentiles of the lifetime maximum of the statistic over 1000 healthy lives. Alarms are evaluated on 400 further healthy and aging lives per realization. Table~\ref{tab:seq} gives $N_\mathrm{FA,90}$, the cycle count by which 90\% of the aging lives have raised an alarm. Unlike the pointwise $\Nninety$, it is a first-alarm time. Pooling sessions has the largest effect. With $\rho=0.6$, correlated errors delay detection by 11-12k cycles for both averaging methods, consistent with $M_\mathrm{eff}$. The EWMA gains little over the block mean. This confirms that the temperature error, not the decision rule, limits detection.

\begin{table}[t]
\centering
\caption{Sequential monitoring, 1000 sessions per life, $\sigma_T=1$~K (median of 10 realizations)}
\label{tab:seq}
\setlength{\tabcolsep}{3pt}
\begin{tabular}{@{}lcccc@{}}
\toprule
 & \multicolumn{2}{c}{$\rho=0$} & \multicolumn{2}{c}{$\rho=0.6$} \\
\cmidrule(lr){2-3}\cmidrule(l){4-5}
Chart (threshold) & $P_\mathrm{FA,life}$ & $N_\mathrm{FA,90}$ & $P_\mathrm{FA,life}$ & $N_\mathrm{FA,90}$ \\
\midrule
Shewhart (1\% per decision) & 100\% & 16.8k$^\ast$ & 100\% & 19.8k$^\ast$ \\
Shewhart (1\% per life) & 1.1\% & 56.8k & 1.0\% & 57.9k \\
Block mean, $M=20$ (1\% per life) & 1.5\% & 34.0k & 0.9\% & 46.0k \\
EWMA, $\lambda=0.05$ (1\% per life) & 1.3\% & 30.3k & 1.3\% & 41.4k \\
\bottomrule
\multicolumn{5}{@{}l@{}}{\footnotesize $^\ast$Dominated by false alarms. $P_\mathrm{FA,life}$ from $10\times400$ lives, CI $\approx\pm0.3\%$.}
\end{tabular}
\end{table}

\subsection{Electro-Thermal Cross-Sensitivity}
\label{sec:rth}
Until now, only the electrical resistance aged. In practice, the thermal path can also age, for example by die-attach fatigue. Fig.~\ref{fig:thermal} explains what happens then. The higher thermal resistance raises the true junction temperature by $\Delta R_\mathrm{th}P$. Without a TSEP, the temperature is estimated with the thermal model of the new device, $\hat T_\mathrm{j}=T_\mathrm{c}+R_{\mathrm{th,tot}}(0)\,\hat v\hat\imath$. This estimate is too low by $\Delta R_\mathrm{th}P$, i.e., $e_T=-\Delta R_\mathrm{th}P$ in \eqref{eq:meas}. The compensation is therefore too weak, and the uncompensated temperature increase appears as an increase of the electrical resistance:
\begin{equation}
d_\mathrm{app}\approx d_\mathrm{el}+S_T\,P\,\Delta R_\mathrm{th},
\label{eq:dapp}
\end{equation}
where $d_\mathrm{el}$ is the true electrical aging and $d_\mathrm{app}$ the apparent aging seen by the monitor.

\begin{figure}[t]
\centering
\includegraphics[width=\columnwidth]{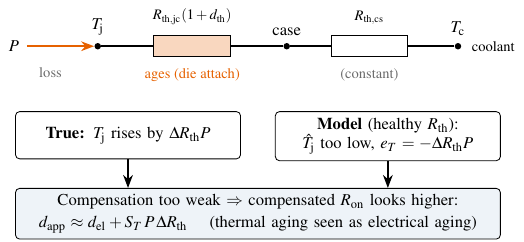}
\caption{Why thermal-path aging appears as electrical aging. The aged junction-to-case thermal resistance raises the true junction temperature, but a model with the healthy thermal resistance does not see this rise. The compensation is too weak, and the apparent resistance increase $d_\mathrm{app}$ follows \eqref{eq:dapp}.}
\label{fig:thermal}
\end{figure}

Noise-free simulations (0.6-1.2 times the nominal current, +5-20\% $R_\mathrm{th,jc}$) agree with \eqref{eq:dapp} within 0.17~pp (Fig.~\ref{fig:etmap}). The same term bounds the indirect solder contribution in power-cycled SiC MOSFETs in \cite{mustafa2026}. When the thermal term in \eqref{eq:dapp} equals the detection limit \eqref{eq:rule}, we obtain the smallest detectable thermal-resistance increase:
\begin{equation}
\Delta R_\mathrm{th,min}=\frac{3.61\,\sigma_y}{S_T\,P}\approx\frac{3.61\,\sigma_T}{P\sqrt{M_\mathrm{eff}}}.
\label{eq:rthmin}
\end{equation}
Interestingly, $S_T$ cancels in the approximation, which holds when the temperature error dominates $\sigma_y$. A lower sensitivity reduces the thermal signal, but it reduces the temperature noise by the same factor. At the mean loss of the profile, 56~W, and $\sigma_T=1$~K, an $R_\mathrm{th,jc}$ increase alone of 3.6\% reaches $P_\mathrm{d}=0.9$ for 20 sessions, and 16\% is needed for single sessions. These values hold within 6\% also for the median measured device of Section~\ref{sec:exp}.

This has a practical consequence. With this single indicator, electrical-only, thermal-only and combined degradation with the same $d_\mathrm{app}$ cannot be distinguished. Sessions at different loss levels, or an independent thermal indicator \cite{vanderbroeck2020,eleffendi2017}, could separate the two paths.

\begin{figure}[t]
\centering
\includegraphics[width=\columnwidth]{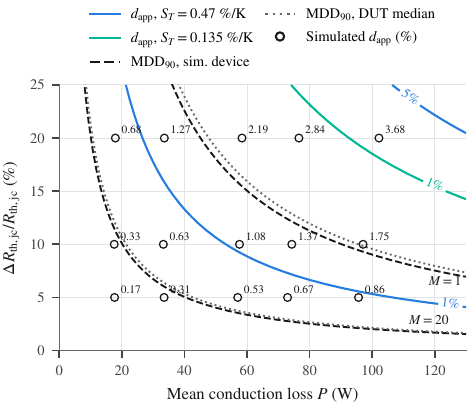}
\caption{Thermal-path aging alone with a model-based $\hat T_\mathrm{j}$ ($R_\mathrm{th,jc}=0.40$~K/W). Solid lines: apparent increase $d_\mathrm{app}=1\%$ and 5\% from \eqref{eq:dapp}; these lines scale with $S_T$. Dashed/dotted lines: detection limit $d_\mathrm{app}=\MDD$ at $\sigma_T=1$~K from \eqref{eq:rthmin}, nearly independent of $S_T$. Circles: noise-free simulation (values in \%).}
\label{fig:etmap}
\end{figure}

%======================================================================
\section{Experimental-Data-Based Evaluation}
\label{sec:exp}
%======================================================================
The simulations use a datasheet device and assumed aging laws. This section tests the framework with real aging data. The aging trajectories are \emph{measured}, whereas the temperature errors are \emph{injected in software}. These errors are either synthetic or an empirical residual of the tester. Fig.~\ref{fig:workflow} summarizes the procedure.

\begin{figure}[t]
\centering
\includegraphics[width=\columnwidth]{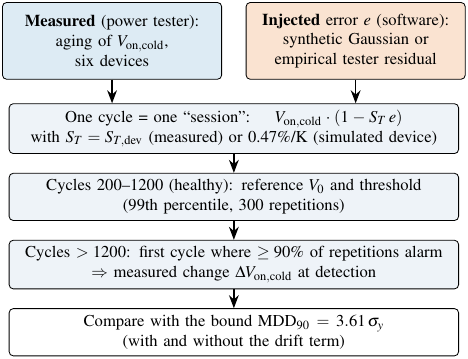}
\caption{Procedure of the experimental-data-based evaluation. Measured aging data (blue) are combined with software-injected temperature errors (orange). Reference and threshold come from the healthy start of the test; the measured change at detection is compared with the bound.}
\label{fig:workflow}
\end{figure}

\subsection{Test Data and Device-Specific Sensitivity}
Six SiC MOSFETs of type IMZA120R026M2H (1200~V, TO-247-4) \cite{imza120r026m2h} were power-cycled at Fraunhofer ENAS. In a power-cycling test, the device is repeatedly heated by its own load current and then cooled, which accelerates package wear-out. The tests were run in MOSFET mode on two benches (DUT 0-2 and 3-5) of a MicReD Industrial power tester with liquid cooling. All parameters were constant: 28.2~A, $t_\mathrm{on}/t_\mathrm{off}=2/6$~s, $\Delta\Tj\approx100$~K, $T_\mathrm{j,max}\approx150~^\circ$C and a specified gate voltage of $+16/-8$~V.

In each cycle, the tester records four quantities: the on-state voltage $V_\mathrm{on,cold}$ at load current shortly after turn-on, the loss $P$ at the end of the pulse, and $T_\mathrm{j,min}$ and $T_\mathrm{j,max}$. The temperatures are obtained from a body-diode TSEP (100~mA, $\sqrt t$ extrapolation). Because the current and the starting temperature are fixed, a change of $V_\mathrm{on,cold}$ reflects a change of $\Ron$; $V_\mathrm{on,cold}$ therefore serves as a proxy for $\Ron$.

The device-specific temperature sensitivity is computed from the voltage at the start and at the end of the pulse. It is the secant
\begin{equation}
S_{T,\mathrm{dev}}=\frac{V_\mathrm{hot}/V_\mathrm{on,cold}-1}{T_\mathrm{j,max}-T_\mathrm{j,min}},\qquad V_\mathrm{hot}=P/I_\mathrm{L},
\label{eq:stdev}
\end{equation}
taken as the median over the first 1000 cycles. This is an average slope between 50 and 150~$^\circ$C, whereas $S_T$ in \eqref{eq:meas} is a local slope. The measured devices have 0.10-0.18\%/K (Table~\ref{tab:dut}). This is lower by a factor of 3.3-6.2 than for the simulated device (secant 0.59\%/K).

\begin{table}[t]
\centering
\caption{Measured devices and SPICE operating point (28.2~A, 50~$^\circ$C); $S_T$: secant 50-150~$^\circ$C}
\label{tab:dut}
\setlength{\tabcolsep}{2.4pt}
\begin{tabular}{@{}lcccccc@{}}
\toprule
 & \multicolumn{3}{c}{Measured} & \multicolumn{3}{c}{SPICE model \cite{ifx_spice_g2}} \\
\cmidrule(lr){2-4}\cmidrule(l){5-7}
DUT & $V_\mathrm{on,cold}$ & $N_\mathrm{EOL}$ & $S_{T,\mathrm{dev}}$ & $V_\mathrm{GS,eq}$ & $S_T$ & $\Delta V_\mathrm{th}$ for \\
 & (V) & (k) & (\%/K) & (V) & (\%/K) & $+5\%$ (V) \\
\midrule
0 & 2.22 & 89.1 & 0.150 & 10.45 & 0.146 & 0.13 \\
1 & 2.65 & 91.8 & 0.096 & 10.05 & 0.056 & 0.10 \\
2 & 2.61 & 70.7 & 0.096 & 10.08 & 0.063 & 0.10 \\
3 & 2.28 & 59.5 & 0.141 & 10.39 & 0.133 & 0.13 \\
4 & 2.17 & 63.9 & 0.180 & 10.51 & 0.156 & 0.14 \\
5 & 2.40 & 53.2 & 0.129 & 10.26 & 0.106 & 0.11 \\
\midrule
Model & 0.89 & - & - & 16 (spec.) & 0.725 & 0.64 \\
\bottomrule
\end{tabular}
\end{table}

\begin{figure*}[t]
\centering
\includegraphics{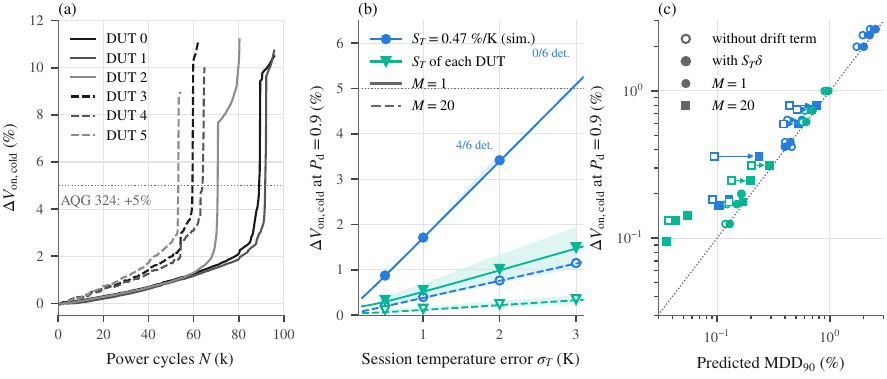}
\caption{Six power-cycled devices. (a) Measured increase of $V_\mathrm{on,cold}$ (rolling median of 501 cycles). (b) Injected synthetic Gaussian error: measured $\Delta V_\mathrm{on,cold}$ at the first cycle with $P_\mathrm{d}=0.9$ (median and range of the devices); lines: \eqref{eq:rule} with the median sensitivity; labels: number of detected devices if fewer than six. (c) Injected empirical residual $e_T$ of Section~\ref{sec:meas}, per device, versus \eqref{eq:rule} without (open) and with the drift term $S_T\delta$ (filled); colors as in (b). All points in (b) and (c) are error-injection results, not inverter measurements.}
\label{fig:exp}
\end{figure*}

\subsection{Gate-Voltage Discrepancy and Threshold-Voltage Sensitivity}
\label{sec:vgs}
The measured values do not match the manufacturer's SPICE model \cite{ifx_spice_g2} at the specified gate voltage. At 16~V, the model gives $V_\mathrm{on,cold}=0.89$~V and a sensitivity of 0.73\%/K, much different from the measurements. The model reproduces each measured $V_\mathrm{on,cold}$ only at a lower, \emph{equivalent} gate voltage $V_\mathrm{GS,eq}=10.1$-10.5~V. At this voltage, the model's sensitivity, which was not used in the fit, is 0.06-0.16\%/K and shows the same ranking as the measured devices (Table~\ref{tab:dut}).

A possible explanation is a low gate overdrive. In a SiC MOSFET, the channel resistance falls with temperature, whereas the drift-layer resistance rises. At low gate voltage, the channel part is larger, so the two effects partly cancel and the overall sensitivity is low. This explanation is plausible but not established: the terminal gate voltage was not measured, and the threshold voltage or the model could also deviate. We distinguish therefore the specified (16~V), the equivalent model (10.1-10.5~V) and the actual, unmeasured gate voltage.

At low overdrive, $\Ron$ also becomes sensitive to the threshold voltage $V_\mathrm{th}$. A threshold shift of only 0.10-0.14~V (Table~\ref{tab:dut}), as reported under power cycling \cite{luo2020vth,heimler2023} but not measured here, would raise $V_\mathrm{on,cold}$ by 5\%. To check which mechanism dominates, we compare the relative increase of the cold voltage with that of the compensated hot voltage. The measured ratio (0.91-1.09) matches a series resistance increase in the model (0.81-0.87), not a threshold shift (1.79-1.95). Thus, the aging is mainly resistive; the threshold-drift share is model-dependent and at most 6-23\%.

\subsection{Measured Aging With Injected Temperature Error}
Fig.~\ref{fig:exp}(a) shows the measured aging. $V_\mathrm{on,cold}$ first rises slowly by 2-3.5\% and then jumps by 5-8\%. The +5\% criterion is reached after 53k-92k cycles, without an increase of the thermal resistance.

In the tester, the temperature is controlled, so these data contain no realistic estimation error. To emulate an inverter, we add it in software (Fig.~\ref{fig:workflow}). Each measured cycle is treated as one session, and its $V_\mathrm{on,cold}$ is multiplied by $1-S_Te$, where $e$ is a synthetic Gaussian error. For $S_T$, we use either the measured $S_{T,\mathrm{dev}}$ (as a local sensitivity) or the 0.47\%/K of the simulated device. Cycles 200-1200 are treated as healthy: they give the reference $V_0$ and the threshold (99th percentile over 300 repetitions). Detection is counted only after cycle 1200. Taking the reference and the threshold from disjoint halves of this range changes the results by at most 0.07~pp.

The results are shown in Fig.~\ref{fig:exp}(b). With 0.47\%/K and $\sigma_T=1$~K, the measured change at the first cycle with $P_\mathrm{d}=0.9$ is 1.71\% for single sessions, as in the simulation. At 2~K, only four devices are detected before $N_\mathrm{EOL}$, and at 3~K none. With the lower measured sensitivity $S_{T,\mathrm{dev}}$, a change of 0.36-0.69\% is detected at 1~K, and all devices are detected even at 3~K. The lower sensitivity thus relaxes the temperature requirement about threefold. Over all detected cases, the bound \eqref{eq:rule}, with the measured scatter used as $\sigma_\varepsilon$, deviates by at most 0.08~pp ($S_{T,\mathrm{dev}}$) and 0.18~pp (0.47\%/K).

\subsection{Empirical Temperature Residuals}
\label{sec:meas}
Synthetic Gaussian errors are idealized. To test the bound with a realistic error series that also contains drift, we derive an empirical temperature residual from the tester data. A fixed thermal model $\hat T_\mathrm{j,max}=T_\mathrm{j,min}+PR_\mathrm{th,0}$ is compared with the $T_\mathrm{j,max}$ of the TSEP. Here, $R_\mathrm{th,0}$ is the median of $(T_\mathrm{j,max}-T_\mathrm{j,min})/P$ over cycles 200-1200. Because $T_\mathrm{j,min}$ cancels, $e_T=PR_\mathrm{th,0}-\Delta T_\mathrm{j}$ is the discrepancy between the fixed thermal model and the TSEP temperature swing. It is not an independently measured error of an inverter temperature estimator.

The residual is split into a slow drift and a fast part. The drift, defined as the 501-cycle rolling median, stays within $\pm0.5$~K for DUT~0-2 and reaches $+0.75$ to $+1.11$~K at $N_\mathrm{EOL}$ for DUT~3-5. The remaining fast part has $\sigma_T=0.23$-0.27~K and 1.0-1.3~K, respectively. It is approximately Gaussian, with negligible observed lag-one autocorrelation ($|\rho_1|\le0.02$) and negligible observed correlation with the $V_\mathrm{on,cold}$ scatter.

For the injection, the drift is kept in place, and the fast part is circularly shifted to generate 300 dependent realizations. Fig.~\ref{fig:exp}(c) compares the resulting detection limits with the bound. Without the drift term, \eqref{eq:rule} deviates by up to 0.43~pp (0.47\%/K) and 0.13~pp ($S_{T,\mathrm{dev}}$). Adding $S_T$ times the drift at detection reduces this to 0.14 and 0.09~pp. Below about 0.15\%, non-white bench noise and the resolution of the trajectories set a floor.

The SiC residual has no independent temperature reference. Public data of three Si IGBT modules with a thermocouple on the die \cite{perezfarre2026} provide such a reference. They are used here only to characterize a thermal-model error, without an $\MDD$ evaluation. The estimate $\hat T_\mathrm{j}=T_\mathrm{c}+R_\mathrm{th,0}P$ per 8-s cycle is calibrated with the same procedure. As $R_\mathrm{th,jc}$ rises by 18-26\%, the estimation error reaches $-9$ to $-13$~K at failure. It exceeds the 20-session limit \eqref{eq:driftlim} (0.33-0.63~K, with the empirical $M_\mathrm{eff}$) after only 7-12\% of the life. The residual (0.7-1.1~K) is also correlated more strongly than an AR(1) process: $\rho_{10}=0.41$-0.55 instead of $\rho_1^{10}=0.02$-0.20. Consequently, the standard deviation of its 20-cycle averages is 1.2-1.5 times that predicted by \eqref{eq:meff} with $\rho^k$. The empirical $\rho_k$ of the first half, however, predicts the second half within 0.88-1.02. Two lessons follow: averaging can expose even a small drift, and real errors need not follow an AR(1) model, so the measured autocorrelation should be used.

%======================================================================
\section{Discussion and Limitations}
\label{sec:disc}
%======================================================================
Three design rules follow for the investigated conditions:
\begin{enumerate}
\item \emph{Repeatability before accuracy:} The temperature estimate must be repeatable from session to session rather than absolutely accurate. This holds provided that constant errors, cooling and operating points stay as they were when the baseline was learned.
\item \emph{Pool sessions, but watch drift:} Decisions should pool several sessions and use a threshold calibrated on the lifetime. At the same time, the drift of the temperature estimate must be bounded or tracked.
\item \emph{Per-device baseline:} The healthy baseline should be learned for each device, not for the fleet.
\end{enumerate}

The study has several limitations. A rise of the compensated $\Ron$ indicates a resistance change, not its mechanism. Heavy-tailed errors, transient thermal impedance, switching losses, other load profiles and additive aging were not considered. No inverter temperature estimator was evaluated: the SiC residual is a discrepancy between two estimates, and the IGBT data have an independent reference but a different technology and no $\MDD$ evaluation. The injection experiment therefore does not validate the complete physical compensation chain. Equation \eqref{eq:sigy} assumes independent electrical noise; the non-white bench noise therefore contributes to the underestimation of small $\MDD$ values. Finally, the gate voltage of the test is not established, and the measured sensitivities are secants.

%======================================================================
\section{Conclusion}
\label{sec:concl}
%======================================================================
This paper asked how small an on-state resistance increase of a SiC MOSFET can be detected reliably when the junction temperature is only estimated. A Neyman-Pearson bound relates this limit to the session temperature error, its correlation and the number of averaged sessions: a degradation is detected reliably when it is about 3.6 times larger than the standard deviation of the decision statistic. For $S_T=0.47\%$/K, a 1~K session error limits detection to 1.7\% for single sessions and 0.38\% for 20 sessions. On six measured aging trajectories with an injected empirical residual, the prediction including drift agrees with the empirical results within 0.14~pp. The low sensitivity of the measured devices relaxes the temperature requirement about threefold. Reliable detection therefore requires a temperature estimate that is both precise between sessions and stable over the lifetime. Future work will measure the session-to-session error of a real inverter temperature estimator.

%======================================================================
\section*{Tool Use}
%======================================================================
Generative artificial intelligence (AI) tools were used in the preparation of this manuscript for typesetting, for grammar and language editing, and for the creation of figures. The authors reviewed and edited all AI-assisted content and take full responsibility for the content of this paper.

\bibliographystyle{IEEEtran}
\bibliography{references}

\end{document}